\documentclass[11pt,journal,onecolumn]{IEEEtran}

\usepackage{cite}
\usepackage{amsmath,amssymb,amsfonts}
\usepackage{amsthm}
\usepackage{graphicx}
\usepackage{booktabs}
\usepackage{multirow}
\usepackage{url}
\usepackage{tikz}
\usepackage{pgfplots}
\pgfplotsset{compat=1.18}
\usetikzlibrary{arrows.meta, positioning, calc}

\newtheorem{proposition}{Proposition}
\newcommand{\Hb}{H_{\mathrm{b}}}

\begin{document}

\title{Entropy-Bounded Secret Key Generation in a Live 5G~NR Stack: Guard-Band Extraction and an Emulated-Channel Operating Envelope}

\author{Sachinkumar~B.~Mallikarjun\IEEEauthorrefmark{1} and Hans~D.~Schotten\IEEEauthorrefmark{1}\IEEEauthorrefmark{2}\\[1.5ex]
{\normalsize\normalfont
\IEEEauthorrefmark{1}Division of Wireless Communications and Radio Navigation,\\
Department of Electrical and Computer Engineering,\\
RPTU University Kaiserslautern-Landau, Kaiserslautern, Germany\\[0.5ex]
\IEEEauthorrefmark{2}German Research Center for Artificial Intelligence (DFKI), Kaiserslautern, Germany\\[0.5ex]
E-mail: \{mallikar, schotten\}@rptu.de, schotten@dfki.de}%
\thanks{This work was supported by the German Federal Ministry of Research, Technology, and Space (BMFTR) under the projects ``Open6GHub+'' (16KIS2406) and ``SUSTAINET\_guarDian'' (16KIS2239K). The authors alone are responsible for the content.}%
}

\maketitle

\begin{abstract}
Physical-layer secret key generation (SKG) from 5G~NR SRS and CSI-RS can run inside a 5G~NR stack with the signalling defined in our companion work, but a protocol that completes does not show that its keys are secret. In an OpenAirInterface gNB and UE over the air, hash-matched sessions carried almost no randomness: the quantiser emitted one 12-bit word on 99.7\% of probes, and the length rule $n - S_{\text{leaked}} - \epsilon$ reported a 1{,}908-bit key from about one bit. We bound the key length by an entropy estimate that both nodes compute on the reconciled bits, and keep only subbands far from the per-probe median on every third probe. No over-the-air session on a near-line-of-sight laboratory link yields a key; through a hardware channel emulator, the stack keys on ten of ten CDL-C fading sessions and refuses every frozen-channel control. A campaign of 73 valid runs over 35 scenarios maps the operating envelope, and a one-parameter model reproduces its Doppler sweep and places the limit near 9\,Hz for the 4\,ms probe offset. With one SKG context per UE at the gNB, two UEs key concurrently: all 42 keys of 21 two-UE runs match between the gNB and the respective UE, with a legitimate disagreement of at most 1.2\%.
\end{abstract}

\begin{IEEEkeywords}
5G NR, physical layer security, secret key generation, min-entropy, privacy amplification, channel emulation, OpenAirInterface, SRS, CSI-RS.
\end{IEEEkeywords}

\section{Introduction}
\label{sec:intro}

\IEEEPARstart{P}{hysical}-layer secret key generation (SKG) derives a shared symmetric key from the randomness of a reciprocal wireless channel~\cite{maurer1993, ahlswede1993}. Two parties that observe correlated channel estimates quantise them, reconcile their disagreements over a public channel, and compress the result by privacy amplification so that the key is close to uniform given everything an eavesdropper has seen~\cite{bennett1995, ill1989}. In 5G~NR time-division duplex (TDD), the Sounding Reference Signal (SRS) gives the gNB a frequency-domain estimate of the uplink channel and the CSI Reference Signal (CSI-RS) gives the UE an estimate of the downlink channel on the same carrier, which makes bilateral SKG possible without new waveforms~\cite{mallikarjunWiMob2026}.

Our companion paper~\cite{ws13companion} defines how this procedure runs inside a 5G~NR stack: probes are paired implicitly from the system frame number (SFN) and slot, all signal processing before reconciliation is local, and reconciliation is carried by a schedule-setup message M0 and three RRC messages M1 to M3. That work validates the protocol. It deliberately does not report key lengths, because a hash match between the two nodes shows only that both computed the same function of their inputs. Whether those inputs contained secret randomness is a separate question, and it is the subject of this paper.

The question matters because the failure it guards against is silent. Privacy amplification is commonly sized as $n - S_{\text{leaked}} - \epsilon$, where $n$ is the number of quantised bits, $S_{\text{leaked}}$ the number of bits disclosed during reconciliation, and $\epsilon$ a security margin. That rule assumes the $n$ bits are independent and uniform. When they are not, the key it produces is longer than the randomness it contains, both nodes still agree, and nothing in the protocol flags the problem. The concern is old~\cite{jana2009, mathur2008}, but to our knowledge it has not been quantified inside a running cellular stack.

This paper makes the following contributions.
\begin{itemize}
\item \emph{Entropy audit of live in-stack sessions} (Section~\ref{sec:ota}). Five over-the-air sessions in an OpenAirInterface (OAI) gNB and UE all reached a hash match with zero residual disagreement. An audit of their quantised bit streams shows that the two audited sessions with the lowest disagreement carried about 1 and 15 bits of min-entropy, against reported keys of 1{,}908 and 1{,}866 bits, and that disagreement and entropy fell together across the sessions.
\item \emph{Guard-band extraction with an entropy-bounded key length} (Section~\ref{sec:extractor}). A selection stage keeps only subbands far from the per-probe median on every $D$-th probe and sends the kept positions in M1. The key length is set by an entropy estimate that both nodes evaluate on the same reconciled bits and the same public mask, so it needs no further signalling.
\item \emph{Over-the-air negative result} (Section~\ref{sec:ota}). On a near-line-of-sight laboratory link, and after correcting two upstream OAI estimator defects, the reciprocal component is a single wideband gain; per-subband correlation stays below 0.23 and no session yields a key.
\item \emph{First entropy-bounded in-stack keys} (Section~\ref{sec:emu}). Through a Keysight F8820B channel emulator, the stack yields verified keys on ten of ten CDL-C fading sessions and refuses every frozen-channel control.
\item \emph{An operating envelope from a 35-scenario campaign} (Section~\ref{sec:campaign}), covering SNR, Rician $K$-factor, Doppler, delay spread, realistic composite channels, and constant-magnitude channels that produce agreement without secrecy.
\item \emph{A guard-band disagreement model} (Section~\ref{sec:model}). With one parameter fitted to the baseline, it reproduces the measured kept-bit disagreement from 1.25 to 104\,Hz Doppler and gives the Doppler limit as a function of the SRS/CSI-RS offset.
\item \emph{Two-UE operation} (Section~\ref{sec:eve}). The gNB keeps one SKG context and one probe schedule per UE without changing the messages. In 21 two-UE runs through the emulator, all 42 keys match, and the legitimate disagreement stays at the single-UE level.
\end{itemize}

The paper also has clear limits. The entropy-bounded length measures the randomness of a key, not its secrecy from an eavesdropper whose channel is correlated with that of the legitimate UE, and such an eavesdropper is not analysed here. The entropy estimate is a model, and the positive results come from an emulated channel. Section~\ref{sec:limits} states these limits.

\section{Related Work}
\label{sec:related}

\emph{SKG on 5G~NR.} Wang~\textit{et~al.}~\cite{wang2025realtime} and Guo~\textit{et~al.}~\cite{guo2025highentropy} integrate DM-RS-based key generation into OAI, and Liu~\textit{et~al.}~\cite{liu2024dwt} verify a DWT-based DM-RS scheme in a 5G~NR PHY stack. Bagheri~\textit{et~al.}~\cite{bagheri2024phyveg} evaluate SRS reciprocity on OAI offline, Li~\textit{et~al.}~\cite{li2025beamspace} and Ye~\textit{et~al.}~\cite{ye2025dmrs} propose LDPC reconciliation for NR, and Tan~\textit{et~al.}~\cite{tan2025asymmetric} treat uplink/downlink asymmetry. Our earlier work established bilateral SRS/CSI-RS SKG offline~\cite{mallikarjunWiMob2026} and its in-stack protocol~\cite{ws13companion}. None of these works report a key length bounded by the entropy of the quantised bits, and none evaluates SKG inside a running stack over a controlled set of channels.

\emph{Entropy and predictability.} Jana~\textit{et~al.}~\cite{jana2009} showed that static or slowly varying environments yield predictable bits and that a mobile adversary can infer key bits from correlated observations; Mathur~\textit{et~al.}~\cite{mathur2008} used guard bands around the quantiser threshold, the same idea as our extractor, and noted the dependence of key rate on channel variation. Edman~\textit{et~al.}~\cite{edman2011} showed that structured environments allow passive inference. The randomness of SKG output is often assessed with the NIST SP~800-22 battery~\cite{nistsp80022}, which tests a finished key and cannot detect a short key that has been stretched by privacy amplification. Min-entropy estimation for non-independent sources is treated in NIST SP~800-90B~\cite{nist80090b}.

\emph{Channel emulation for SKG.} Hardware emulators reproduce 3GPP fading models~\cite{3gpp38901} under repeatable conditions, but they replay finite fading sequences, so independence between runs must be verified rather than assumed (Section~\ref{sec:independence}).

\section{System and Testbed}
\label{sec:system}

\subsection{In-Stack Pipeline}
\label{sec:pipeline}

The gNB (Alice) and UE (Bob) run OAI 5G~NR on two USRP~B210 radios in band n78 at 3.75\,GHz with 40\,MHz bandwidth (106 resource blocks, 30\,kHz subcarrier spacing, 1{,}536-point FFT). The TDD pattern has a 5\,ms period of seven downlink slots, one special slot and two uplink slots. The UE estimates the downlink channel from a CSI-RS in slot~0 and the gNB the uplink channel from an SRS in slot~8, so the two estimates of a probe pair are $\delta = 4$\,ms apart; this was measured on 99\% of paired probes in every live capture. The scheduler sustains one usable SRS every eight frames, i.e.\ a probe rate of 12.5\,Hz.

The in-stack pipeline is defined in~\cite{ws13companion}; we summarise it here. Before probing, the gNB announces the session schedule in M0. Both nodes pair probes implicitly by SFN and slot, extract the same window of $N_{\text{sc}} = 372$ subcarriers, average the amplitudes into $N_{\text{sb}} = 12$ subbands, apply a type-II DCT keeping the first $N_{\text{sb}}/2$ coefficients, normalise each probe to zero mean and unit variance, and quantise one bit per subband against the per-probe median. A session accumulates 900 probes at 80\,ms intervals, i.e.\ 72\,s; the first 250 are discarded, leaving $n = 650 \times 12 = 7{,}800$ quantised positions. The gNB sends M1, which carries the reconciliation payload: either an LDPC syndrome computed with a code rate selected from a BDR hint, or non-interactive cascade parities. The UE reconciles, applies Toeplitz privacy amplification and returns the SHA-256 hash of its key with the leakage and key length in M2; the gNB compares hashes and answers in M3.

\subsection{Over-the-Air Configuration}
\label{sec:ota-config}

The over-the-air sessions use antennas in an indoor laboratory with an approximate line of sight between the radios, which share an external 10\,MHz reference. In the first phase (Section~\ref{sec:ota-audit}) the subcarrier window pair was fixed per deployment by offline replay of the deterministic processing chain~\cite{ws13companion}; in the second phase (Section~\ref{sec:ota-repeat}) the SRS and CSI-RS were pinned to resource blocks 12--43 (11.5\,MHz), with the 372-subcarrier window starting at bin 276 on the gNB and bin 144 on the UE.

\subsection{Channel-Emulator Configuration}
\label{sec:emu-config}

For the emulated results the antennas are removed and the two radios are cabled through a Keysight F8820B radio channel emulator. Each radio transmits into one emulator port and receives from another, and the uplink and downlink pass through two separate unidirectional emulator channels. Both channels play the same fading file from one start command, so the channel is reciprocal by construction. The emulator assigns its emulated base station and mobile to physical ports through a lab profile rather than through the port names in the emulation files, and for all single-UE emulator runs reported here the profile in use assigned the emulated base station to the UE's ports and the emulated mobile to the gNB's ports. The channel that the emulation files call the downlink therefore carried the physical uplink, and vice versa. Because both directions load the same fading file, levels and noise setting in every scenario except one, the exchange has no effect on those results; the exception, a scenario with different SNR on the two links, is reported in Section~\ref{sec:campaign} by its physical orientation. For the two-UE experiments of Section~\ref{sec:eve}, a third radio is cabled to two further ports, and the profile was set to match the cabling. The remaining reciprocity losses are the 4\,ms probe offset, receiver noise, and the two radio front ends. Emulator inputs are configured at 2\,dBm and outputs at $-28$\,dBm; measured at the emulator, the UE and gNB delivered about 12 and 8\,dB less than the configured input level. At these levels the gNB receive gain had to be reduced from 70 to 60\,dB and the UE receive gain from 76 to 66\,dB to keep both receivers linear: at 70\,dB the uplink gain moved only 0.41\,dB per dB of the same fade seen at the UE, against 0.93\,dB/dB at 60\,dB, and at 76\,dB the UE saturated on the fading channel. The measured native SNR of the cabled link is about 29\,dB at the gNB (SRS) and 37\,dB at the UE (CSI-RS).

Two emulator configurations were used. The first (Section~\ref{sec:emu}) is a 3GPP TR~38.901 CDL-C NLOS channel~\cite{3gpp38901} with 300\,ns rms delay spread and a UE moving at 0.5\,m/s (6.25\,Hz maximum Doppler), authored as a geometric route whose fading repeats every 1{,}468\,s. A first version of this route, with propagation delays of 0.57 to 6.0\,$\mu$s, defeated random access because the PRACH arrived outside the cyclic-shift zone of the configured zero-correlation zone; all results use a version with delays of 0.06 to 0.60\,$\mu$s. The second configuration is the 35-scenario set of Section~\ref{sec:campaign}, built mostly on a 24-tap TDL-C NLOS profile.

\section{Signal Model and Key Length}
\label{sec:model-basics}

\subsection{Observations}

Let $H(f_k, t)$ be the reciprocal channel at subcarrier $k$ and time $t$. The gNB and UE observe
\begin{align}
\hat H_A(f_k, t_n) &= \alpha_A H(f_k, t_n) + \Delta_A(f_k) + w_A(f_k, t_n), \label{eq:obs-a}\\
\hat H_B(f_k, t_n) &= \alpha_B H(f_k, t_n - \delta) + \Delta_B(f_k) + w_B(f_k, t_n), \label{eq:obs-b}
\end{align}
where $\alpha_X$ are receive-chain gains, $\Delta_X(f_k)$ calibration residuals, $w_X$ independent noise, and $\delta$ the offset between the uplink and downlink estimates of probe $n$. Under a Rician model with factor $K$, only the scattered component, with variance $\sigma_H^2/(K+1)$, varies from probe to probe; the line-of-sight component is deterministic and contributes no key material. An eavesdropper more than $\lambda/2 = 4$\,cm from both nodes observes $\hat H_E = \alpha_E H_E + w_E$ with $H_E$ assumed independent of $H$~\cite{zhang2020frontier}. This assumption is not tested in this paper.

\subsection{Reciprocity and Disagreement}
\label{sec:rho}

After subband averaging, DCT denoising and per-probe $z$-score normalisation, we model the pair of observations at one subband of one probe as jointly Gaussian with zero mean, unit variance and correlation $\rho$. Normalisation removes frequency-flat gain asymmetry and calibration offsets exactly~\cite{ws13companion}, so we write
\begin{equation}
\rho = \rho_0 \, \rho_\delta, \qquad \rho_\delta = J_0^2(2\pi f_d \delta),
\label{eq:rho}
\end{equation}
where $\rho_0$ collects noise and residual frequency-selective calibration mismatch, and $\rho_\delta$ is the Jakes correlation of received power across the offset $\delta$ at maximum Doppler $f_d$~\cite{jakes1974}. Median quantisation of all bits then disagrees with probability $p_e = \arccos(\rho)/\pi$~\cite{zhang2020frontier}. With $\rho_0 = 1$ and $x = 2\pi f_d\delta \ll 1$, the offset alone sets the floor
\begin{equation}
p_e^{(\delta)} = \tfrac{1}{\pi}\arccos\!\bigl(J_0^2(x)\bigr) \approx 2 f_d \delta,
\label{eq:floor}
\end{equation}
which is 5.0\% at 6.25\,Hz and 8.3\% at 10.4\,Hz (3\,km/h) for the live $\delta = 4$\,ms~\cite{ws13companion}. This term alone exceeds what a high-rate reconciler corrects, which is why Section~\ref{sec:extractor} discards bits near the threshold.

\subsection{Key Length}
\label{sec:keylength}

Let $\mathbf{a}$ be the gNB's quantised vector and $\mathbf{V}$ everything the eavesdropper observes, including the reconciliation messages. By the leftover hash lemma~\cite{ill1989, bennett1995}, Toeplitz privacy amplification to $\ell$ bits gives a key within statistical distance $\varepsilon$ of uniform conditioned on $\mathbf{V}$ if
\begin{equation}
\ell \le H_\infty(\mathbf{a} \mid \hat H_E) - S_{\text{leaked}} - 2\log_2(1/\varepsilon),
\label{eq:lhl}
\end{equation}
and under the decorrelation assumption $H_\infty(\mathbf{a} \mid \hat H_E) = H_\infty(\mathbf{a})$. The rule $\ell = n - S_{\text{leaked}} - \epsilon$, used in our earlier work, follows from~\eqref{eq:lhl} with $\epsilon = 2\log_2(1/\varepsilon)$ only if $H_\infty(\mathbf{a}) = n$, i.e.\ if the $n$ bits are independent and uniform. The secret key rate per bit $1 - \Hb(p_e)$ rests on the same assumption. Consecutive probes 80\,ms apart and adjacent subbands within a coherence bandwidth are correlated, so $H_\infty(\mathbf{a})$ can be far below $n$; Section~\ref{sec:ota-audit} shows by how much. Because neither node can measure $H_\infty(\mathbf{a})$ directly, the key length must be set from an estimate.

\section{Guard-Band Extraction and Entropy-Bounded Length}
\label{sec:extractor}

\subsection{Selection Stage}

The median quantiser emits $N_{\text{sb}}$ bits per probe whatever the channel. Bits whose normalised value lies near the median are decided by noise and disagree across the nodes, and on a slowly varying channel successive probes repeat much of the same pattern. A selection stage between quantisation and reconciliation addresses both. The gNB keeps the set
\begin{equation}
\mathcal{K} = \bigl\{(p, s) : p \equiv 0 \!\!\pmod D,\; |\tilde a_p[s] - \operatorname{med}(\tilde a_p)| \ge t\bigr\},
\label{eq:guard}
\end{equation}
where $p$ is the probe index under SFN+slot pairing, $s$ the subband, $t$ the guard threshold in units of the per-probe standard deviation, and $D$ the probe stride. The gNB sends $\mathcal{K}$ in M1 as a bit mask over the $n$ quantised positions, the UE keeps the same positions whatever its own values, and both reconcile the compacted vectors of length $|\mathcal{K}|$. Selection depends only on the distance from the median, not on its sign, so for a distribution symmetric about the median the mask reveals which positions were kept but not their bit values. All results use $t = 0.7$ and $D = 3$.

\begin{proposition}
\label{prop:guard}
Let $(X, Y)$ be jointly Gaussian with zero mean, unit variance and correlation $\rho \in (0,1)$, and keep a sample when $|X| \ge t$. The kept fraction is $2Q(t)$ and the probability that $\operatorname{sign}(X) \ne \operatorname{sign}(Y)$ among kept samples is
\begin{equation}
p_{\mathcal{K}}(\rho, t) = \frac{1}{Q(t)} \int_t^\infty \phi(x)\, \Phi\!\Bigl(-\frac{\rho x}{\sqrt{1-\rho^2}}\Bigr) \mathrm{d}x,
\label{eq:pk}
\end{equation}
where $\phi$, $\Phi$ and $Q = 1 - \Phi$ are the standard normal density, distribution and tail functions.
\end{proposition}

\begin{proof}
$P(|X| \ge t) = 2Q(t)$. Given $X = x$, $Y \sim \mathcal{N}(\rho x, 1-\rho^2)$, so $P(Y < 0 \mid X = x) = \Phi(-\rho x / \sqrt{1-\rho^2})$ for $x > 0$. By symmetry the case $x \le -t$ contributes equally; dividing the two contributions by $2Q(t)$ gives~\eqref{eq:pk}.
\end{proof}

For $t = 0.7$ and $D = 3$ the model predicts a kept fraction of $2Q(0.7)/3 = 16.1\%$; the measured value across the keyed sessions of the scenario campaign is 16.5 to 17.4\% (1{,}288 to 1{,}361 of 7{,}800 positions), the small excess being consistent with the median of 12 samples lying slightly off zero. The extractor lowers disagreement strongly: at $\rho = 0.93$, \eqref{eq:pk} gives 0.70\% against 12.0\% for all bits.

\subsection{Entropy Estimate and Key Length}

After reconciliation both nodes hold the same kept bits and the same mask, so any function of the two can set the key length without further signalling. We use the nearest-neighbour estimate
\begin{equation}
H_{\mathcal{K}} = f(a_t) \sum_p \min\!\Bigl(k_p\, f(a_s),\, \log_2 \tbinom{N_{\text{sb}}}{N_{\text{sb}}/2}\Bigr),
\label{eq:hk}
\end{equation}
where $k_p$ is the number of kept bits of probe $p$, $a_t$ the agreement rate between consecutive kept samples of the same subband, $a_s$ the agreement rate between consecutive kept subbands of the same probe, and $f(a) = (1-r)/(1+r)$ with $r = \max(0, 2a - 1)$, the effective-sample-size factor of a first-order autoregressive sequence with lag-one correlation $r$. The per-probe cap, $\log_2\binom{12}{6} = 9.85$ bits, is the most a median split of 12 subbands can carry. The key length is
\begin{equation}
m = H_{\mathcal{K}} - S_{\text{leaked}} - \epsilon,
\label{eq:m}
\end{equation}
and the session is refused if $m \le 0$. $H_{\mathcal{K}}$ is a model, not a measurement of min-entropy; Sections~\ref{sec:emu} and~\ref{sec:campaign} test it against channels on which the true entropy is close to zero, where it must return close to zero. Key lengths reported in Sections~\ref{sec:emu} to~\ref{sec:eve} are those the stack issued with~\eqref{eq:m}.

Before the shared estimate was introduced, the live system used a per-node veto: each node bounded the entropy of its own bit vector from the same two agreement rates and refused the session if the bound fell below half the leakage. That bound could only veto, not set the length, because the two nodes compute it on bit vectors that differ by the disagreement rate. Equation~\eqref{eq:hk}, evaluated after reconciliation, removes that restriction.

\subsection{Signalling Cost}

When the stage is active, M1 sets a flag and carries the uncompacted length $n$ and the mask, $\lceil n/8 \rceil = 975$ bytes at $n = 7{,}800$, and the reconciliation length field holds $|\mathcal{K}|$. With LDPC parity sized for the kept bits, M1 measured 1{,}050 to 1{,}073 bytes in the sessions of Section~\ref{sec:emu}, against 387 bytes without the mask and 3{,}940 bytes for the cascade payload~\cite{ws13companion}. No other message changes.

\section{Over the Air: Agreement Without Key Material}
\label{sec:ota}

\subsection{Session Outcomes}
\label{sec:ota-sessions}

Five consecutive in-stack sessions were run over the air with the median quantiser and no guard band, LDPC configured as primary and the cascade (block size 4, four passes) as secondary reconciler, $n = 7{,}800$ and $\epsilon = 32$, with configuration and geometry fixed. The UE's belief-propagation decoder was not yet implemented at the time, so every session reconciled with the cascade~\cite{ws13companion}. All five completed M0 to M3, reached a hash match and an accept with zero residual disagreement, and produced five distinct hashes~\cite{ws13companion}. Table~\ref{tab:ota-sessions} lists them together with the key length that the rule $n - S_{\text{leaked}} - \epsilon$ assigned. Read at face value, three sessions produced long keys and two fell short of 256 bits.

\begin{table}[t]
\centering
\caption{Over-the-Air In-Stack Sessions (Median Quantiser, Cascade, $n = 7{,}800$)}
\label{tab:ota-sessions}
\footnotesize
\begin{tabular}{lrrrrr}
\toprule
\textbf{Sess.} & \textbf{Err.} & $\boldsymbol{p_e}$ \textbf{(\%)} & $\boldsymbol{S_{\text{leaked}}}$ & $\boldsymbol{\beta}$ & $\boldsymbol{n - S - \epsilon}$ \\
\midrule
1 & 22 & 0.282 & 5{,}912 & 0.037 & 1{,}856 \\
2 & 20 & 0.256 & 5{,}902 & 0.034 & 1{,}866 \\
3 & 802 & 10.282 & 7{,}560 & 0.493 & 208 \\
4 & 738 & 9.462 & 7{,}698 & 0.458 & 70 \\
5 & 4 & 0.051 & 5{,}860 & 0.008 & 1{,}908 \\
\bottomrule
\end{tabular}
\\[1mm]
\parbox{\columnwidth}{\footnotesize Err.: pre-reconciliation mismatches. $\beta = n\Hb(p_e)/S_{\text{leaked}}$. Last column: key length under the independent-bit rule, in bits. All sessions: hash match, accept, zero residual disagreement.}
\end{table}

\subsection{Entropy Audit}
\label{sec:ota-audit}

A hash match proves that both nodes computed the same function of their inputs; it says nothing about the randomness of those inputs. Table~\ref{tab:audit} audits the gNB's quantised streams by the number of distinct 12-bit words emitted across the 650 key probes and the share of the most frequent word, which gives the per-probe min-entropy $H_\infty = -\log_2(\text{top-word share})$.

\begin{table}[t]
\centering
\caption{Min-Entropy of the Over-the-Air Quantised Streams (650 Probes, $N_{\text{sb}} = 12$)}
\label{tab:audit}
\footnotesize
\setlength{\tabcolsep}{4pt}
\begin{tabular}{rrrrrr}
\toprule
$\boldsymbol{p_e}$ \textbf{(\%)} & \textbf{Words} & \textbf{Top word} & $\boldsymbol{H_\infty}$\textbf{/probe} & \textbf{Total} & \textbf{Reported} \\
\midrule
0.051 & 3 & 99.7\% & 0.00 & $\approx 1$\,b & 1{,}908\,b \\
0.256 & 6 & 98.5\% & 0.02 & $\approx 15$\,b & 1{,}866\,b \\
9.46 & 19 & 56.2\% & 0.83 & $\approx 540$\,b & 70\,b \\
23 & 35--41 & 21--25\% & 2.1 & $\approx 1{,}400$\,b & -- \\
\bottomrule
\end{tabular}
\\[1mm]
\parbox{\columnwidth}{\footnotesize The last row is a later session at the same window with the receiver moved, included to show the trend.}
\end{table}

At the operating point of the best-looking sessions, the gNB emitted the same word on 99.7\% of probes. Both nodes quantised a nearly constant, spectrally flat window, dominated by the frequency response common to the two radios, agreed on it, and the independent-bit rule reported a 1{,}908-bit key from about one bit of shared randomness. Across the table, disagreement and entropy fall together: every change that lowered the disagreement also removed randomness, and the two sessions the leakage rule labelled failures were the only ones whose bits varied. The per-node veto of Section~\ref{sec:extractor}, applied to the bits of the 0.051\% session, returns a bound of 29 bits against 2{,}769 leaked and refuses it.

The audit also exposes a trap in deployment tuning. The subcarrier window pair of these sessions had been chosen by replaying the processing chain over candidate windows and selecting the one with the lowest disagreement~\cite{ws13companion}. Minimising disagreement over windows selects flat regions on which both nodes agree because nothing there varies. The window sweep now rejects any candidate whose quantised output is degenerate on either node before ranking the remainder.

\subsection{Reciprocity Campaign Under Controlled Movers}
\label{sec:ota-campaign}

Nineteen further captures were recorded on the same link with the schedule, window pair and entropy screening fixed and the environment varied: a static room, a stationary obstacle, and six movers (a rotating fan, a foam block carried through the path, hands at the antennas, the receiver moved by hand, and combinations). Each capture records the full 1{,}536-bin magnitude envelope on both nodes at every probe. Reciprocity was measured at bin level as the cross-node correlation of the frequency-selective residual, after removing each node's per-probe common mode, against a permutation-null floor of about 0.19. The static room and stationary obstacle sit at the floor. Every mover produces reciprocity, at 0.56 to 0.91 for the best bin pairs.

None produces a key. The headline figures are maxima over $2.4 \times 10^6$ bin pairs, whose median is $+0.004$; the pairs the quantiser actually compares, aligned subbands, correlate at $-0.40$ to $+0.03$ on every capture, and the per-bit disagreement is 0.43 to 0.56 under every quantiser and subband count tried. To convert this into a requirement, the pipeline was run on an in-stack test injector that synthesises an eight-tap, frequency-selective channel with independent per-node noise. Under an LDPC leakage model with efficiency 0.9 it yields a positive key for an aligned per-subband correlation of $\rho \gtrsim 0.54$ with all bits kept, which coincides with the feasibility condition $\Hb(\arccos(\rho)/\pi) < 0.9$; the measured link sits near $\rho = 0$.

\subsection{Estimator Defects and Repeat Campaign}
\label{sec:ota-repeat}

After this campaign, a code audit found two defects in the upstream OAI estimators. At the gNB, the SRS estimator took the sequence-shift and frequency-position parameters from each other's PDU fields; with full-band SRS the two coincide, but when the SRS is pinned to a subset of resource blocks the estimate moves to the wrong blocks. At the UE, the CSI-RS estimator read its locally generated reference at the FFT-relative subcarrier index, while the shared generator, since upstream commit \texttt{044ca835d62}, writes it at the resource-block-relative index. With the UE's carrier offset of 900 subcarriers, every UE estimate was formed against the reference of a different resource block: blocks 0 to 30 against those of blocks 75 to 105, blocks 53 to 105 against those of blocks 0 to 52, and blocks 31 to 52 against a zero reference. This preserves per-block magnitude but adds a fixed pseudo-random rotation, which the interpolation filter mixes across neighbouring blocks, leaving a static, non-reciprocal ripple and a 22-block gap in the UE envelope. The UE defect has since been fixed upstream; the gNB defect was still present when the tree was merged with OAI \texttt{develop} in September 2026. The 19-capture campaign above was affected on the UE side, so its conclusion was provisional.

With both estimators corrected and the SRS and CSI-RS pinned to resource blocks 12--43, a static capture places the UE estimate at the predicted subcarriers, and the mean frequency profiles of the two nodes correlate at 0.89 without spectral reversal. The repeated campaign confirms and sharpens the earlier finding. A rotating fan between the radios produces a wideband gain correlated at 0.74 across the nodes, with a decorrelation time of about 0.3 to 0.4\,s, while the per-subband residual after removing that gain correlates at $-0.05$ on average. A steel plate moved through a cluttered path raises the wideband correlation to 0.72 to 0.91 and gives, for the first time, a measurable per-subband correlation, with a mean of at most 0.23 and up to 0.42 in individual subbands. Every live session in this campaign was refused. The per-probe normalisation discards the wideband gain, which is the only strongly reciprocal quantity on this link. A capture with nothing moving, recorded as a control, reached 0.0 to 0.3\% live disagreement and was refused with an entropy bound of one bit, the plainest example of agreement without key material in this work.

The laboratory link therefore offers one strong reciprocal degree of freedom, set by how fast and how deeply the path is perturbed, and almost none across frequency. Whether the pipeline can turn a frequency-selective reciprocal channel into keys cannot be decided in that room, which motivates the emulator.

\section{Emulated CDL-C Channel: First Entropy-Bounded Keys}
\label{sec:emu}

All sessions in this section run the complete in-stack path through the emulator with $N_{\text{sb}} = 12$, 900 probes per cycle at 80\,ms with the first 250 discarded, $\epsilon = 32$, and LDPC as primary reconciler. Every run is recorded in a results ledger with its channel, settings, outcome and key hash.

\subsection{Median Quantiser}

On a TDL-A channel with 30\,ns delay spread, the two nodes agree closely, with a per-bin magnitude correlation of 0.984 over 800 paired probes against 0.04 when the UE is shifted by one probe. The channel is, however, nearly flat across the 11.5\,MHz window (bin-power correlation 0.91 at 1.44\,MHz spacing), so the twelve bits of a probe repeat each other, and the session was refused with an entropy estimate of 1{,}835 bits against 6{,}890 leaked. The CDL-C channel is frequency selective as built (bin-power correlation 0.27 to 0.31 at 1.44\,MHz on the gNB), and its single-bin correlation at the 80\,ms probe spacing is 0.44 to 0.52, reaching zero after about three probes. Table~\ref{tab:emu-median} lists the median-quantiser sessions: all were refused, with or without receiver saturation. Replaying the stack's own accounting on the 66\,dB capture for every subband count from 2 to 12 gives a negative net key in every case, because consecutive probes agree on 73 to 79\% of bits and LDPC at its realised efficiency leaks about twice the Slepian--Wolf amount.

\begin{table}[t]
\centering
\caption{Median Quantiser on the Emulated Channel ($n = 7{,}800$)}
\label{tab:emu-median}
\footnotesize
\begin{tabular}{lrrrrl}
\toprule
\textbf{Channel} & \textbf{UE gain} & $\boldsymbol{p_e}$ \textbf{(\%)} & \textbf{Leak} & $\boldsymbol{H}$ & \textbf{Outcome} \\
\midrule
TDL-A 30\,ns & 76\,dB & 5.95 & 6{,}890 & 1{,}835 & refused \\
CDL-C 300\,ns & 76\,dB & 9.74 & 7{,}552 & 1{,}389 & refused \\
CDL-C 300\,ns & 76\,dB & 9.28 & 7{,}464 & 1{,}375 & refused \\
CDL-C 300\,ns & 66\,dB & 4.92 & 6{,}698 & 1{,}040 & refused \\
\bottomrule
\end{tabular}
\\[1mm]
\parbox{\columnwidth}{\footnotesize $H$: per-node entropy bound. The LDPC rate hint of 2\% was exceeded in every case, so the leakage shown is that of the cascade retry.}
\end{table}

The 4.92\% disagreement of the unsaturated CDL-C session is close to the 5.0\% floor that~\eqref{eq:floor} predicts from the 4\,ms offset alone at 6.25\,Hz, which suggests that the offset, not noise, dominates the median quantiser's errors on this channel.

\subsection{Guard-Band Extractor}

Before the live runs, replaying the per-probe values of the 66\,dB capture through the unmodified C implementation of the extractor with $t = 0.7$ and $D = 3$ gave a 149-bit key with matching hashes, and a single probe pattern repeated for a whole cycle gave none. The parameters were chosen on two captures, so the live sessions of Table~\ref{tab:emu-keys} are an out-of-sample test.

\begin{table}[t]
\centering
\caption{Live Guard-Band Sessions on CDL-C 300\,ns ($t = 0.7$, $D = 3$)}
\label{tab:emu-keys}
\footnotesize
\setlength{\tabcolsep}{4pt}
\begin{tabular}{lrrrrrl}
\toprule
\textbf{Run} & \textbf{Kept} & \textbf{Err.} & \textbf{Leak} & $\boldsymbol{H_{\mathcal{K}}}$ & \textbf{Key} & \textbf{Hash} \\
\midrule
\multicolumn{7}{l}{\emph{LDPC rate hint 1.5\%}} \\
4 & 1{,}335 & 3 & 393 & 631 & 206 & \texttt{a319d514} \\
5 & 1{,}336 & 0 & 393 & 609 & 184 & \texttt{5ab6b090} \\
6 & 1{,}317 & 0 & 388 & 515 & 95 & \texttt{722a7dcb} \\
7 & 1{,}337 & 1 & 394 & 506 & 80 & \texttt{3d9f39a0} \\
8 & 1{,}397 & 1 & 411 & 610 & 167 & \texttt{9c4a7756} \\
9 & 1{,}341 & 0 & 395 & 615 & 188 & \texttt{b355e322} \\
10 & 1{,}321 & 1 & 389 & 709 & 288 & \texttt{1f0cd865} \\
\multicolumn{7}{l}{\emph{LDPC rate hint 0.5\%}} \\
12$^{a}$ & 1{,}305 & 1 & 214 & 623 & 377 & \texttt{fd93bfd6} \\
13$^{b}$ & 1{,}367 & 0 & 224 & 596 & 340 & \texttt{6ac8a6b1} \\
14 & 1{,}331 & 1 & 218 & 547 & 297 & \texttt{a7a81923} \\
\midrule
\multicolumn{7}{l}{\emph{Frozen channel (controls)}} \\
S1$^{c}$ & 1{,}301 & 1 & 383 & 12 & 0 & refused \\
S2 ($\times 3$) & 864 & 0 & 255 & 0 & 0 & refused \\
11 ($\times 2$) & 1{,}296 & 0 & 212 & 0 & 0 & refused \\
\bottomrule
\end{tabular}
\\[1mm]
\parbox{\columnwidth}{\footnotesize Kept: $|\mathcal{K}|$ of 7{,}800. Err.: pre-reconciliation mismatches among kept bits. Leak: LDPC parity bits. Key: $m$ of~\eqref{eq:m}, in bits. Hash: first 32 bits of the key's SHA-256, identical on both nodes. $^{a}$110 of its 650 key probes replay the fading of run~7. $^{b}$310 of 650 replay run~9. $^{c}$Fading stopped at probe 301; 51 of the 650 key probes were still fading.}
\end{table}

Every fading session produced a key in its first cycle. Across the ten runs, 8 of 13{,}387 kept bits disagreed before reconciliation (0.06\%), against 4.9 to 9.7\% for all bits on the same channel, and LDPC converged in one to three iterations. The entropy estimate was 506 to 709 bits per cycle, or 0.38 to 0.54 bits per kept bit, and the key 80 to 288 bits at the original rate hint of 1.5\%. Since the measured disagreement never exceeded 0.22\%, the hint was lowered to 0.5\%, the only change between the two groups: leakage fell from 388--411 to 214--224 bits and the keys rose to 297--377 bits, with no decoding failure. At one key per 72\,s cycle this is 1.1 to 5.2\,bps.

\subsection{Frozen-Channel Controls}

The controls test whether the key length measures entropy or agreement. With the fading frozen at the emulator, the two nodes agree on essentially every kept bit, which by agreement alone would be the best channel in the table, and the estimate returns 0 to 12 bits; all six cycles across the three controls were refused, on the LDPC attempt and on the cascade retry. Run~11 was intended as a fading run and was found from its capture to be frozen at a strongly frequency-selective snapshot (4.2\,dB ripple across the window); it kept as many bits as the fading runs and was still refused, so frequency selectivity without time variation is not counted as entropy.

\subsection{Independence of the Runs}
\label{sec:independence}

The emulator replays its fading whenever two runs land on the same position of its 1{,}468\,s loop. Cross-correlating every pair of captures shows that runs 4 to 10 and 14 are mutually independent (largest correlation 0.08 to 0.15), while runs 12 and 13 share 110 and 310 of their 650 key probes with runs 7 and 9 (correlation 0.91 and 0.98 over the shared stretch). Run~13 is therefore only about half an independent sample. The gNB stops after the first successful cycle, so each run yields at most one key.

\section{Scenario Campaign: Operating Envelope}
\label{sec:campaign}

\subsection{Design}

A campaign between 13 and 18 November 2026 swept one channel property at a time on the emulator, with everything else fixed: the guard-band extractor with $t = 0.7$ and $D = 3$; LDPC reconciliation with a rate hint of 0.5\%, which discloses about 220 parity bits per cycle; the entropy-bounded length~\eqref{eq:m} with $\epsilon = 32$; the SRS and CSI-RS pinned to resource blocks 12--43; 900 probes per cycle at 80\,ms with probes 250--899 used for the key; gNB and UE receive gains of 60 and 66\,dB. The gNB stops after the first successful cycle and otherwise continues for a few cycles, three in most runs. Any run in which a fixed setting was found to have changed, the link dropped before a cycle completed, or the wrong emulation was loaded is marked void in the ledger and excluded; 73 of 99 runs are valid.

Table~\ref{tab:scenarios} lists the 35 scenarios that produced valid runs. Group~01 is a 24-tap 3GPP TR~38.901 TDL-C NLOS Rayleigh channel with 300\,ns rms delay spread and 6.25\,Hz maximum Doppler (0.5\,m/s); groups 02 to 07 modify one property of it. Groups 08 and 09 are geometric CDL-C routes. Group 10 combines properties into four composite scenarios. Group 11 contains deterministic and strongly line-of-sight channels: a single constant path, static or with a 6.25\,Hz Doppler shift, and a direct path with three weak Rayleigh reflections at 20, 35 and 50\,ns, i.e.\ a Rician channel with $K = 20$ or 30\,dB. AWGN is reported as the effective SNR per link, combining the injected noise with the measured native floors of 29\,dB (uplink) and 37\,dB (downlink); the file nominally at 30\,dB therefore delivers 26.5 and 29.2\,dB.

\begin{table*}[t]
\centering
\caption{Scenario Campaign: Valid Runs, Keys, Kept-Bit Disagreement and Entropy Estimate}
\label{tab:scenarios}
\footnotesize
\begin{tabular}{llcccccc}
\toprule
\textbf{Group} & \textbf{Scenario} & \textbf{Indep.} & \textbf{Runs} & \textbf{Keyed} & \textbf{Key (bits)} & \textbf{Disagr. (\%)} & $\boldsymbol{H_{\mathcal{K}}}$ \textbf{(bits)} \\
\midrule
01 & Baseline: TDL-C 300\,ns, 6.25\,Hz, Rayleigh & A & 3 & 3 & 257--326 & 0.39--0.89 & 508--569 \\
06 & Baseline, realisation B & B & 3 & 3 & 240--325 & 0.45--1.00 & 486--578 \\
06 & Baseline, realisation C & C & 3 & 3 & 242--361 & 1.13--1.26 & 489--614 \\
\midrule
02 & SNR 26.5 / 29.2\,dB (file ``30\,dB'') & A & 2 & 2 & 328--412 & 0.83--1.27 & 580--660 \\
02 & SNR 19.5 / 19.9\,dB & A & 2 & 2 & 249--350 & 0.45--0.66 & 503--601 \\
02 & SNR 14.8 / 15.0\,dB & A & 2 & 2 & 275--331 & 0.45--0.76 & 523--583 \\
02 & SNR 9.9 / 10.0\,dB & A & 2 & 2 & 184--233 & 0.75--1.14 & 436--481 \\
02 & SNR 5.0 / 5.0\,dB & A & 2 & 2 & 331--366 & 1.06--1.30 & 577--616 \\
02 & SNR 0 / 0\,dB & A & 3 & 0 & \multicolumn{3}{c}{link failed; no cycle completed} \\
02 & SNR 9.9 (gNB) / 19.9 (UE)\,dB & A & 2 & 2 & 155--321 & 0.38--0.52 & 402--574 \\
\midrule
03 & Rician $K = 0$\,dB & A & 2 & 2 & 397--402 & 0.15--0.22 & 652--656 \\
03 & Rician $K = 3$\,dB & A & 2 & 2 & 312--429 & 0.29--0.60 & 564--684 \\
03 & Rician $K = 6$\,dB & A & 2 & 2 & 337--389 & 0.74--0.75 & 590--640 \\
03 & Rician $K = 10$\,dB & A & 2 & 1 & 240 & 0.52--2.39 & 419--529 \\
\midrule
04 & Doppler 1.25\,Hz (0.1\,m/s) & A & 2 & 2 & 216--329 & 0.52--0.75 & 466--582 \\
04 & Doppler 18.75\,Hz (1.5\,m/s) & A & 2 & 0 & -- & 5.82--7.28 & 499--635 \\
04 & Doppler 62.5\,Hz (5\,m/s) & A & 2 & 0 & -- & 37.8--43.8 & -- \\
04 & Doppler 104\,Hz (30\,km/h) & A & 2 & 0 & -- & 44.3--49.7 & -- \\
\midrule
05 & Delay spread 30\,ns & A & 2 & 0 & -- & 2.92--4.98 & 273--319 \\
05 & Delay spread 100\,ns & A & 2 & 2$^{a}$ & 46--122 & 0.97--2.18 & 298--373 \\
05 & Delay spread 1000\,ns & A & 2 & 0 & -- & 3.40--5.34 & 555--647 \\
\midrule
07 & $K = 6$\,dB and SNR 15\,dB & A & 2 & 2 & 395--400 & 0.30--1.05 & 645--652 \\
08 & CDL-C route, stop-and-go & yes & 3 & 2$^{b}$ & 396--407 & 0.00--0.07 & 33--658 \\
09 & CDL-C route, free-space path loss & yes & 2 & 2 & 206--279 & 0.00--0.07 & 458--530 \\
\midrule
10 & Indoor office: 30\,ns, $K = 6$\,dB, 25\,dB & yes & 2 & 0 & -- & 3.85--5.34 & 226--312 \\
10 & Urban street: 18.75\,Hz, 15\,dB & yes & 2 & 0 & -- & 6.60--8.16 & 471--651 \\
10 & Cell edge: 5\,dB & yes & 1 & 0 & -- & 1.07--1.78 & 447--500 \\
10 & Vehicle 30\,km/h: 104\,Hz, 15\,dB & yes & 1 & 0 & -- & 46.0--50.9 & -- \\
\midrule
11 & Single constant path, static & yes & 2 & 0 & -- & 0.00 & 0 \\
11 & Single constant path, 6.25\,Hz shift & yes & 2 & 0 & -- & 0.00 & 0 \\
11 & As above, SNR 25\,dB & yes & 2 & 0 & -- & 0.00--0.12 & 0 \\
11 & As above, SNR 15\,dB & yes & 2 & 0 & -- & 0.00--0.81 & 0 \\
11 & Rician $K = 20$\,dB (reflections $-20$\,dB) & yes & 2 & 0 & -- & 6.32--11.25 & 17--28 \\
11 & Rician $K = 30$\,dB (reflections $-30$\,dB) & yes & 2 & 0 & -- & 1.68--3.14 & 0 \\
11 & As above, SNR 15\,dB & yes & 2 & 0 & -- & 2.79--6.38 & 0 \\
\midrule
\multicolumn{3}{l}{\textbf{Total}} & \textbf{73} & \textbf{38} & & & \\
\bottomrule
\end{tabular}
\\[1mm]
\parbox{\textwidth}{\footnotesize Indep.: fading realisation; A, B, C are the three TDL-C realisations, ``yes'' marks scenarios with their own realisation. SNR: effective uplink / downlink. Disagr.: pre-reconciliation disagreement among kept bits, over all cycles of the valid runs. $H_{\mathcal{K}}$: entropy estimate of~\eqref{eq:hk}, over all cycles where it was computed. $^{a}$Both keys after one or two failed cycles. $^{b}$The third run started in the stopped segment of the route and was refused (Section~\ref{sec:agreement}).}
\end{table*}

\subsection{Results by Property}

\emph{Baseline and realisations.} All nine runs on the three independent TDL-C realisations produced a key in the first cycle, 240 to 361 bits, with kept-bit disagreement of 0.39 to 1.26\%.

\emph{SNR.} Keys were produced at every effective SNR from 29.2 down to 5.0\,dB. Disagreement rises as SNR falls, from 0.45--0.66\% at about 20\,dB to 1.06--1.30\% at 5\,dB, and one 5\,dB run needed a second cycle after an LDPC failure. At 0\,dB the UE attached once and lost the link after about 33\,s, and two further attempts never attached; the lower limit is therefore set by the radio link, not by key extraction. The upper limit of the usable range is about 20\,dB, because above that the injected noise falls below the 29\,dB native uplink floor. The cell-edge scenario of group~10 has the same parameters as the 5\,dB point but an independent realisation, and it failed in all three cycles at 1.07 to 1.78\%. The 5\,dB point is therefore marginal: whether it keys depends on the realisation.

\emph{Rician $K$.} Keys were produced at $K = 0$, 3 and 6\,dB, and the entropy estimate falls with $K$ as the deterministic component grows. At $K = 10$\,dB one run produced a 240-bit key and the other failed all three cycles, the last at 1.28\%.

\emph{Doppler.} Keys were produced at 1.25 and 6.25\,Hz and at no higher value. At 18.75\,Hz the kept-bit disagreement was 5.8 to 7.3\%, on two runs, and 6.6 to 8.2\% on the independent urban-street realisation; at 62.5 and 104\,Hz it approached 50\%. The maximum usable Doppler therefore lies between 6.25 and 18.75\,Hz; Section~\ref{sec:model} locates it.

\emph{Delay spread.} 300\,ns is the best of the three tested values. At 30\,ns the band is nearly flat (bin-power correlation 0.81 at 1.44\,MHz on the gNB, against 0.19 to 0.24 at 300\,ns), so after per-probe normalisation the kept bits follow noise: disagreement rose to 2.9--5.0\% and the entropy estimate fell to 273--319 bits. At 100\,ns keys appeared only after failed cycles. At 1000\,ns a few percent of the energy falls beyond the 2.34\,$\mu$s cyclic prefix and adds estimation noise; disagreement rose to 3.4--5.3\% although the entropy estimate stayed high.

\emph{Composite channels.} None of the four group-10 scenarios produced a key, each for a reason isolated by the single-property sweeps: the indoor office combines the flatness of 30\,ns with a line-of-sight component; the urban street has 18.75\,Hz Doppler; the cell edge sits at the marginal 5\,dB point; and the vehicle at 30\,km/h decorrelates the two nodes completely.

\emph{Geometric routes.} Both CDL-C routes produced keys while the UE moved, with 0 or 1 disagreeing kept bits per cycle.

\subsection{Agreement Without Secrecy}
\label{sec:agreement}

In three conditions the two nodes agreed almost perfectly and every session was still refused, because the entropy estimate fell below the leakage.

On the single constant path, static or with a 6.25\,Hz Doppler shift, the channel magnitude is constant. Both nodes quantise the same fixed frequency pattern, imposed by the radios, and agree on 99.2 to 100\% of kept bits in every cycle, better than any fading scenario. The entropy estimate is 0 in every cycle, and all were refused. An implementation that accepted keys on agreement would have produced a predictable constant here, known to anyone who measured the same setup. With AWGN at 25 and 15\,dB the estimate remained 0, so on a constant-magnitude channel it does not count independent receiver noise as randomness at either level. That result is deliberately narrow: it shows the estimator's behaviour on a channel with no entropy and does not calibrate the non-zero estimates elsewhere.

The stop-and-go route gave keys while the UE moved. Its third run started 1{,}019\,s into the route, in the stopped segment: the nodes disagreed on no kept bit, but the estimate was 33 to 54 bits against 216 to 222 leaked, and all three cycles were refused.

With a direct path and reflections 30\,dB below it ($K = 30$\,dB), the nodes disagreed on 1.7 to 3.1\% of kept bits and the estimate was 0. At $-20$\,dB ($K = 20$\,dB) the envelope varied by 1.74\,dB across the window, disagreement rose to 6.3--11.3\% and the estimate to 17--28 bits, still far below the leakage.

\subsection{Independence and Campaign Defects}

Groups 01 to 05 and 07 were compiled from one fading realisation. Group~04 plays the same sequence at different rates, group~05 changes only the tap delays, and group~03 rescales the scattered taps and adds a constant line-of-sight tap. Comparing the first 2{,}000{,}000 bytes of the compiled impulse-response files against the baseline gives 0\% differing bytes for group~04, 31\% for group~05, and 63.2\% for groups 06 and 10, the value two independent sequences give. Within these groups each sweep is therefore a paired comparison on one channel, so a difference between two points is attributable to the swept property; runs from different scenarios in these groups are not independent samples and are not pooled. Independent realisations exist in groups 06, 08, 09, 10 and 11. Every run's offset into the emulator loop is recorded, and the ledger flags any run whose fading overlaps that of another run.

Two defects affected the campaign. The emulator's scenario compiler ignored the distribution-seed field, so the first build of group~06 replayed the baseline exactly; it was rebuilt and verified on the unit by its output gain (0.88\,dB, against 0.82\,dB for the baseline). The emulator's lab profile assigned the emulated base station and mobile to the opposite radios from the cabling (Section~\ref{sec:emu-config}); this was found after the campaign and corrected on the unit, and it affects only the unequal-SNR scenario, whose 10\,dB noise reached the gNB and 20\,dB the UE, the reverse of the file name. The UE's CQI and the gNB-side degradation confirm that orientation, which Table~\ref{tab:scenarios} uses. LDPC is the reconciler for every emulated session. The non-interactive cascade, which was the reconciler of the over-the-air sessions (Section~\ref{sec:ota-sessions}), was not evaluated on the emulator because LDPC sufficed at the kept-bit disagreement the guard band produces. It remains in the stack as a fallback and was triggered automatically after LDPC failures (112 times in the campaign logs): it reconciled the kept vector of about 1{,}300 bits but leaked 1{,}000 to 1{,}270 bits, more than the entropy estimate of 250 to 650 bits, so privacy amplification refused. Every key in the campaign therefore came from LDPC, with at most 223 leaked bits, and each LDPC failure cost a full 72\,s cycle.

\section{A Model of the Doppler Limit}
\label{sec:model}

The Doppler sweep shares one realisation across its four points, so it isolates the effect of $\rho_\delta$ in~\eqref{eq:rho}. Two measured quantities test the model.

\emph{Per-bin correlation.} The ledger records, for every capture, the correlation between the gNB's and the UE's per-bin magnitudes. Fitting $c_0$ in $c_0 J_0^2(2\pi f_d \cdot 4\,\text{ms})$ to the mean of the nine baseline-realisation runs at 6.25\,Hz gives $c_0 = 0.897$. Table~\ref{tab:doppler} compares the prediction with the measurements at the other Doppler values; the largest deviation is 0.034, at 62.5\,Hz. Because the emulator sets the maximum Doppler through its impulse-response update rate, a setting that had not otherwise been checked against a measurement, this agreement also confirms the configured Doppler values.

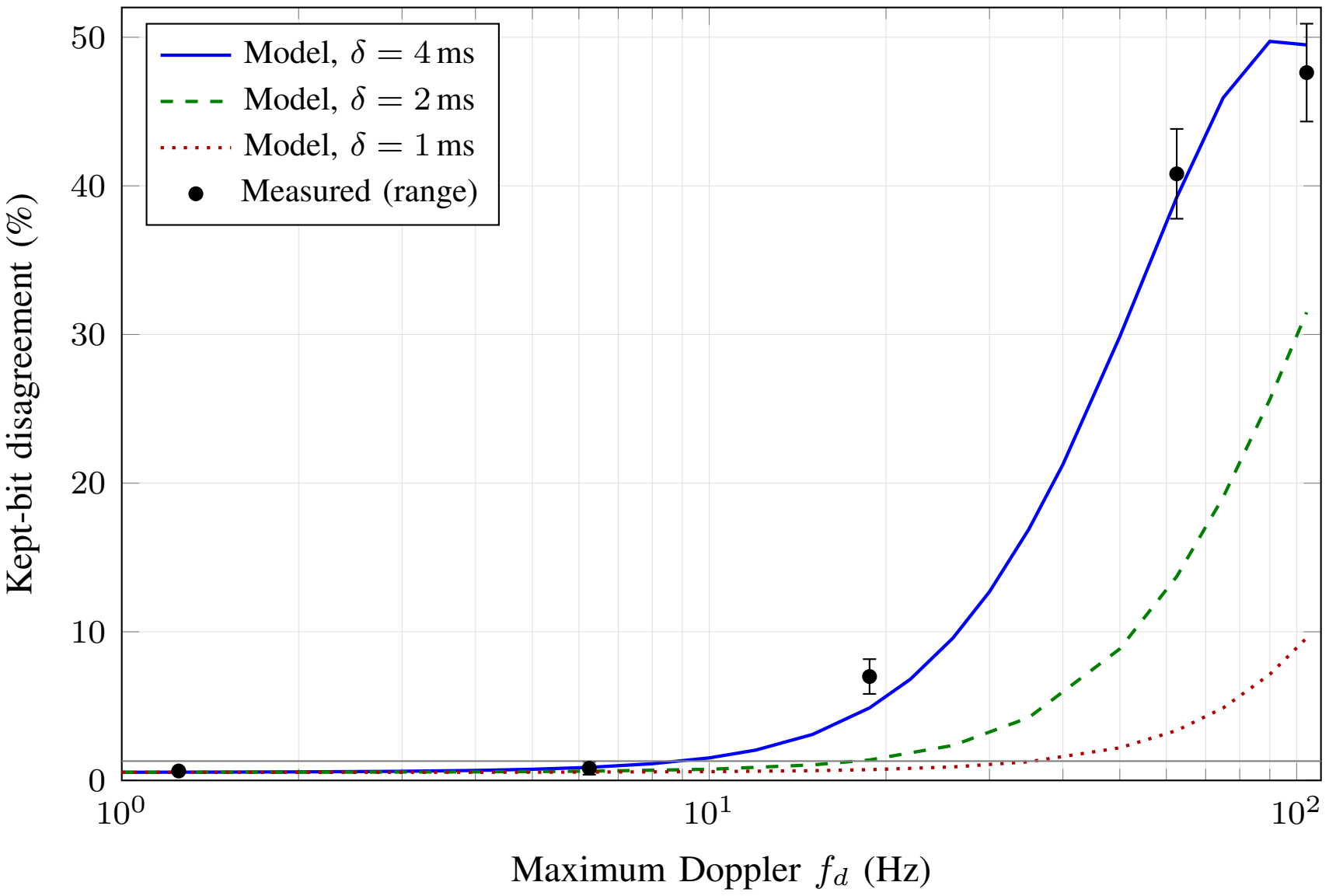
\begin{figure}[t]
\centering
\begin{tikzpicture}
\begin{semilogxaxis}[
  width=0.65\columnwidth, height=0.45\columnwidth,
  xlabel={Maximum Doppler $f_d$ (Hz)},
  ylabel={Kept-bit disagreement (\%)},
  xmin=1, xmax=110, ymin=0, ymax=52,
  legend style={font=\scriptsize, at={(0.02,0.98)}, anchor=north west},
  tick label style={font=\scriptsize}, label style={font=\footnotesize},
  grid=both, grid style={line width=0.1pt, draw=gray!25}]
\addplot[thick, blue] coordinates {
  (1,0.551) (1.5,0.561) (2,0.575) (3,0.615) (4,0.673) (5,0.751) (6.25,0.879)
  (8,1.125) (10,1.516) (12,2.040) (15,3.097) (18.75,4.880) (22,6.807)
  (26,9.583) (30,12.696) (35,16.894) (40,21.254) (50,29.859) (62.5,39.228)
  (75,45.931) (90,49.720) (104,49.486)};
\addlegendentry{Model, $\delta = 4$\,ms}
\addplot[thick, dashed, green!50!black] coordinates {
  (1,0.545) (2,0.551) (4,0.575) (6.25,0.621) (10,0.751) (15,1.046) (18.75,1.380)
  (26,2.355) (35,4.230) (50,8.853) (62.5,13.720) (75,19.064) (90,25.620) (104,31.494)};
\addlegendentry{Model, $\delta = 2$\,ms}
\addplot[thick, dotted, red!70!black] coordinates {
  (1,0.544) (2,0.545) (4,0.551) (6.25,0.562) (10,0.593) (15,0.656) (18.75,0.724)
  (26,0.909) (35,1.257) (50,2.193) (62.5,3.359) (75,4.880) (90,7.132) (104,9.583)};
\addlegendentry{Model, $\delta = 1$\,ms}
\addplot[only marks, mark=*, mark size=1.6pt, black, error bars/.cd, y dir=both, y explicit]
  coordinates {
  (1.25,0.635) +- (0,0.115)
  (6.25,0.825) +- (0,0.435)
  (18.75,6.99) +- (0,1.17)
  (62.5,40.81) +- (0,3.02)
  (104,47.62) +- (0,3.29)};
\addlegendentry{Measured (range)}
\addplot[gray, thin, forget plot] coordinates {(1,1.3) (110,1.3)};
\end{semilogxaxis}
\end{tikzpicture}
\caption{Kept-bit disagreement against maximum Doppler. Lines: Proposition~\ref{prop:guard} with $\rho = \rho_0 J_0^2(2\pi f_d \delta)$ and $\rho_0 = 0.936$ fitted at 6.25\,Hz. Points: measured range over all cycles of the valid runs, including the independent urban-street and vehicle scenarios at 18.75 and 104\,Hz. Grey line: the approximate correction limit of the LDPC rate hint used (1.3\%).}
\label{fig:doppler}
\end{figure}

\emph{Kept-bit disagreement.} The baseline runs on realisations A, B and C disagreed on 105 of 11{,}948 kept bits (0.88\%). Inverting~\eqref{eq:pk} gives $\rho = 0.924$ at 6.25\,Hz, hence $\rho_0 = 0.924/J_0^2(2\pi \cdot 6.25 \cdot 0.004) = 0.936$. With $\rho_0$ held fixed, Proposition~\ref{prop:guard} predicts the disagreement at the other Doppler values (Table~\ref{tab:doppler}, Fig.~\ref{fig:doppler}). The prediction agrees with the measurement at 1.25, 62.5 and 104\,Hz and falls 0.9 to 3.3 percentage points short at 18.75\,Hz, where the measured disagreement is 5.8 to 8.2\% against 4.9\% predicted. The model has one fitted parameter and ignores the dependence of the kept set on the UE's own values, so we read it as locating the limit rather than predicting the disagreement precisely.

\begin{table}[t]
\centering
\caption{Doppler Sweep: Model and Measurement ($\delta = 4$\,ms)}
\label{tab:doppler}
\footnotesize
\setlength{\tabcolsep}{3.5pt}
\begin{tabular}{rccccc}
\toprule
& & \multicolumn{2}{c}{\textbf{Per-bin corr.}} & \multicolumn{2}{c}{\textbf{Kept-bit disagr. (\%)}} \\
\cmidrule(lr){3-4} \cmidrule(lr){5-6}
$\boldsymbol{f_d}$ \textbf{(Hz)} & $\boldsymbol{\rho_\delta}$ & \textbf{Model} & \textbf{Meas.} & \textbf{Model} & \textbf{Meas.} \\
\midrule
1.25 & 0.9995 & 0.897 & 0.910 & 0.56 & 0.52--0.75 \\
6.25 & 0.988 & fit & 0.886 & fit & 0.39--1.26 \\
18.75 & 0.893 & 0.802 & 0.797 & 4.9 & 5.8--8.2$^{a}$ \\
62.5 & 0.223 & 0.200 & 0.166 & 39.2 & 37.8--43.8 \\
104 & 0.011 & 0.010 & 0.011 & 49.5 & 44.3--50.9$^{b}$ \\
\bottomrule
\end{tabular}
\\[1mm]
\parbox{\columnwidth}{\footnotesize Measured correlation: mean over runs. $^{a}$Includes the urban-street scenario (independent realisation, 15\,dB). $^{b}$Includes the 30\,km/h vehicle scenario.}
\end{table}

\emph{Doppler limit.} At the rate hint of 0.5\%, LDPC decoded reliably up to roughly 1.2 to 1.3\% kept-bit disagreement; near that value decoding succeeded or failed from cycle to cycle (a 5\,dB run keyed at 1.30\%, a $K = 10$\,dB cycle failed at 1.28\%). Setting $p_{\mathcal{K}} = 1.3\%$ in~\eqref{eq:pk} gives $\rho = 0.912$, so with $\rho_0 = 0.936$ the timing factor must satisfy $\rho_\delta \ge 0.975$, i.e.\ $f_d \delta \le 0.036$. For the live offset of 4\,ms this places the Doppler limit near 9\,Hz, inside the measured interval of 6.25 to 18.75\,Hz. Because the condition is on the product $f_d\delta$, moving the CSI-RS from slot~0 to slot~6, one slot before the special slot, would reduce $\delta$ to 1\,ms and raise the limit to about 36\,Hz; this configuration has not been tested. Raising the rate hint would extend the limit at the cost of leakage.

The all-bit requirements derived from the over-the-air injector in Section~\ref{sec:ota-campaign}, a per-subband correlation of about 0.54 for a key and 0.87 for two-bit quantisation to pay, do not describe this regime. With the guard band and a fixed high-rate reconciler, what binds is the product $\rho_0 \rho_\delta$ at about 0.91; at 18.75\,Hz $\rho_\delta = 0.893$ clears both earlier thresholds and still fails, as Table~\ref{tab:scenarios} shows.

\section{Two-UE Operation}
\label{sec:eve}

\subsection{Multi-UE Operation}

The single-UE stack kept one SKG context at the gNB, so every UE's SRS fed the same buffer and keys could not match once a second UE attached. The gNB now keeps one SKG context and one probe schedule per RNTI, for up to four UEs, and copies each UE's bits for its own session. The MAC assigns SRS slots in attach order, slots 8, 9, 18 and 19 in frames $\equiv 0 \pmod 8$, and each UE's schedule is anchored on the slot in which its SRS is seen. The CSI-RS stays in slot~0 for every UE, which each UE already uses as its local anchor, so neither the UE nor the M0 to M3 messages change~\cite{ws13companion}. A fifth UE would fall one frame later and is refused.

The slot assignment changes the probe offset. For the second UE $\delta = 4.5$\,ms, and for the third and fourth 9 and 9.5\,ms. By the model of Section~\ref{sec:model}, the Doppler limit at the rate hint used scales as $0.036/\delta$, i.e.\ about 8\,Hz for the second UE and about 4\,Hz for the third and fourth, below the 6.25\,Hz at which the campaign produced keys. Only two UEs were run.

\subsection{Two-UE Runs}

Two scenario groups add a third radio, UE2, on its own emulator ports. UE2 is a full UE: it attaches, probes and runs SKG with the gNB, and the gNB receiver hears both uplinks added together, with the two SRS in different slots. UE1 keeps the baseline TDL-C realisation~A, so both groups are paired with group~01, while UE2's channel takes seven configurations, from byte-identical to that of UE1 to an independent realisation of the same model. Each configuration has three valid runs, and in each run both UEs keyed, giving 42 keys. Five further launches were void for operational reasons: a UE that did not attach or attached too late for the two key cycles to overlap, a gNB stopped before attach, or a run in which no key cycle finished.

\emph{A second UE does not degrade the legitimate key.} Every key's hash matched between the gNB and its UE. The legitimate disagreement was at most 1.2\% on all 42 keys, against 0.39 to 1.26\% for the single-UE baseline (Table~\ref{tab:scenarios}), and the mean key length per configuration was 322 to 375 bits.

\emph{Randomness tests.} The keys are not logged, so all 42 were rebuilt from the gNB's side and used only where the SHA-256 matched the hash that both nodes verified. All 12 applicable NIST SP~800-22 tests~\cite{nistsp80022} pass on the 42 keys (14{,}685 bits). The reconciled kept bits before privacy amplification pass only 4 to 5 of the 12, as in the single-UE campaign, so the extractor's output is not uniform and privacy amplification removes the structure. A uniformity test does not measure secrecy, and what a second receiver with a correlated channel learns about a key is outside the scope of this paper.

\section{Discussion and Limitations}
\label{sec:limits}

\emph{Eavesdropper.} $H_{\mathcal{K}}$ estimates the entropy of the gNB's kept bits, $H(K)$, not their entropy given an eavesdropper's observation. A receiver whose channel is correlated with that of the legitimate UE shares part of the kept bits~\cite{jana2009, edman2011}, so the key length bounds the randomness of the key, not its secrecy against such a receiver. This case is not analysed here.

\emph{The entropy estimate is a model.} $H_{\mathcal{K}}$ accounts for first-order dependence between consecutive probes and adjacent subbands and caps each probe at the entropy of a median split. It returned 0 to 12 bits on every frozen and constant-magnitude channel, but it is not compared here with a min-entropy estimator such as SP~800-90B~\cite{nist80090b}, and dependence beyond first order is not modelled.

\emph{Emulated, not measured, channels.} The positive results come from a cabled emulator whose fading is reciprocal by construction; the laboratory room supplied one wideband degree of freedom and no key. A non-line-of-sight placement with measurable frequency selectivity is needed before any over-the-air claim.

\emph{Rate.} Keys of 46 to 429 bits per 72\,s cycle correspond to 0.6 to 6.0\,bps. The dominant limit is the 12.5\,Hz probe rate that the scheduler sustains; with $D = 3$ and about 0.5 bits of entropy per kept bit, a 256-bit key needs roughly one cycle.

\emph{Fixed reconciler setting.} All campaign runs used one LDPC rate hint, so the failures at the cell-edge point and at $K = 10$\,dB, both near 1.3\%, reflect that setting as well as the channel. Since the cascade fallback leaks more than the entropy estimate at this vector length, each LDPC failure cost a cycle.

\emph{Sample size.} Most scenarios have two valid runs, and the sweeps share one realisation. The envelope is therefore a set of boundaries between keyed and refused points, not a statistical characterisation.

\section{Conclusion}
\label{sec:conclusion}

A secret key generation protocol that runs correctly inside a 5G~NR stack can still produce keys with almost no secret randomness, and nothing in the protocol exchange reveals it. Over the air, sessions with the best agreement carried the least entropy, and the independent-bit length rule reported kilobit keys from about one bit. Bounding the key length by an entropy estimate computed identically on both nodes, and keeping only bits far from the quantiser threshold on every third probe, turned a reciprocal, frequency-selective, time-varying emulated channel into verified keys on every session and refused every static or constant-magnitude channel, including those on which the nodes agreed perfectly. In the campaign, keys were produced at every effective SNR from 5\,dB, where they became realisation-dependent, up to the native SNR of the link; with a Rician $K$ up to about 10\,dB; best at a delay spread near 300\,ns; and at Doppler values up to 6.25\,Hz but not at 18.75\,Hz. A one-parameter model reproduces the Doppler sweep, places the limit near 9\,Hz for the 4\,ms SRS/CSI-RS offset, and shows that slot placement can raise it. With one SKG context per UE, two UEs keyed concurrently with matching hashes on all 42 keys and without loss in the legitimate disagreement. The entropy-bounded length measures the randomness of a key, not its secrecy from a receiver with a correlated channel. The open steps are an over-the-air placement with the frequency selectivity that the emulator supplied, and an analysis of an eavesdropper whose channel is correlated with that of the legitimate UE.

\end{document}